\documentclass[conference,compsoc]{IEEEtran}
\usepackage{makecell}

\ifCLASSOPTIONcompsoc
  \usepackage[nocompress]{cite}
\else
  \usepackage{cite}
\fi

\usepackage{booktabs}
\usepackage{multirow}
\usepackage[table]{xcolor}
\usepackage{adjustbox}
\usepackage[most]{tcolorbox}
\usepackage{xcolor}
\usepackage{tabularx}
\usepackage[most]{tcolorbox}
\usepackage{fvextra}
\usepackage{diagbox}
\usepackage{booktabs}
\usepackage{multirow}
\usepackage{array}
\usepackage[table]{xcolor}
\usepackage{graphicx}

\newcolumntype{O}{>{\columncolor{gray!12}}c}
\usepackage{pifont}
\usepackage{xcolor}
\usepackage[most]{tcolorbox}
\usepackage{xcolor}
\usepackage{listings}
\usepackage{amsmath,amssymb}
\usepackage{algorithm}
\usepackage{algpseudocode}
\usepackage[most]{tcolorbox}
\usepackage{xcolor}
\usepackage[table]{xcolor}
\usepackage{makecell} 
\usepackage{diagbox}  
\usepackage{booktabs}

\usepackage{hyperref}
\algrenewcommand\algorithmicrequire{\textbf{Input:}}
\algrenewcommand\algorithmicensure{\textbf{Output:}}
\algrenewcommand\algorithmiccomment[1]{\hfill \{#1\}}

\usepackage{graphicx}
\usepackage{svg}
\usepackage{svg}
\usepackage{booktabs}
\usepackage{multirow}
\usepackage[table]{xcolor}

\usepackage{booktabs}
\usepackage{multirow}
\usepackage{graphicx}

\usepackage{xcolor}

\begin{document}

\title{SABER: Semantics-Anchored Prompt Obfuscation Optimizer\\ Toward Practical LLM Privacy and IP Protection}

\author{
\IEEEauthorblockN{
Yaxin Li$^{1}$, Pai Zheng$^{1}$, Jiayu Li$^{1}$, Haoran Yan$^{1}$, Diwen Xue$^{3}$, Yan Long$^{12}$
}
\IEEEauthorblockA{
\textit{$^{1}$The Hong Kong University of Science and Technology (Guangzhou)}\\
\textit{$^{1}$The Hong Kong University of Science and Technology}\\
\textit{$^{3}$The Chinese University of Hong Kong}
}
}

\maketitle

\begin{abstract}
Prompt inputs of LLMs contain an increasing amount of sensitive information, ranging from private conversations exposed to third-party routing service providers, to proprietary system prompts and skills that are increasingly commercialized but susceptible to piracy. 
Recently, prompt obfuscation has emerged as a promising methodology that seeks to find alternative, human-unintelligible texts that can still be interpreted by LLMs to generate near-original responses. However, the adaptability and limitations of this approach in real-world settings remain unexplored, posing a prohibitive challenge to this technology's practical applications. 
To address this challenge, our research scrutinizes existing obfuscation designs, and identifies three major roadblocks in existing paradigms, including the benchmark gap of narrow task diversity, the algorithm gap of inadequate task-specific leakage controls, and the metric gap that solely focuses on output lexical similarity while ignoring behavior-level reproduction for both intended users and adversaries. 

Our analysis further uncovers the lack of semantic awareness and controls as the fundamental cause of these practical limitations. Toward closing these gaps, we propose SABER, a \textit{Semantics-Anchored Obfuscation Optimizer} that captures token-level task relevance and LLM's hidden-state information in the optimization process to utilize previously overlooked semantic entropy underpinning behavior-level measurements. 
We further develop the first dedicated prompt obfuscation benchmark featuring diverse real-world tasks and measurements of both textual and functional leakage. Experiments across 160 prompts in four realistic task categories show that SABER preserves 95\% of the original prompts' utility on average while improving performance on complex tasks
by 60.1\% over the strongest existing method.
Moreover, SABER reduces exact and approximate prompt extraction rates from 17.53\% and 42.68\% to 0.03\% and 1.02\%, respectively. Finally, we discuss remaining challenges and important future work, such as improving optimization speed to extend obfuscation from persistent system and skill prompts to real-time user inputs. 

\end{abstract}

\section{Introduction}

\begin{figure}
    \centering
    \includegraphics[width=1\linewidth]{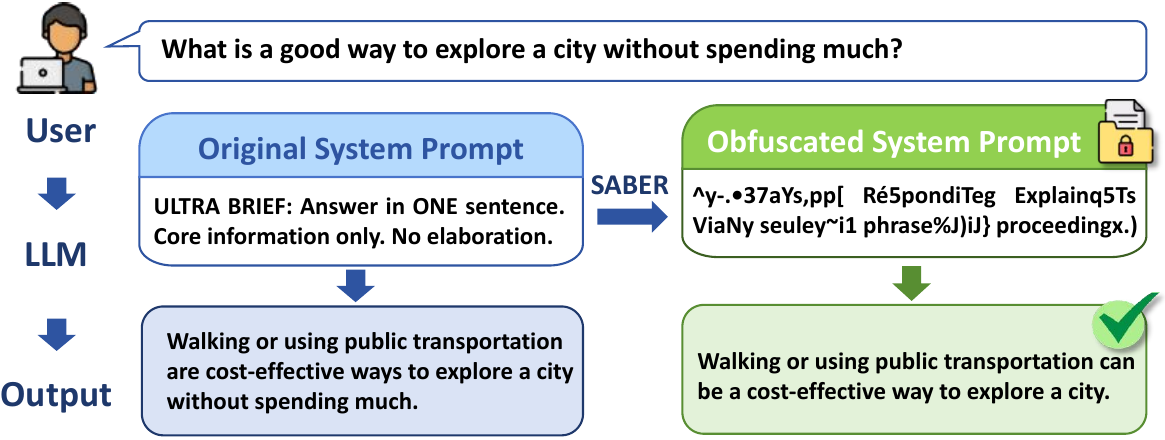}
    \caption{An example of \textsc{SABER}. The obfuscated prompt differs from the original but produces a consistent response to the same query.}
    \label{fig:placeholder}
\end{figure}

This work investigates how to translate the newborn technology of prompt obfuscation into practical privacy and IP protection primitives and verifiable deployment in real-world settings. Textual prompts are becoming one of the most important information carriers in the age of LLM-driven AI technologies. Today, LLM platforms process tens of billions of prompts weekly~\cite{StanfordHAI, Chatterji25,li2026devil}, average prompt lengths have nearly quadrupled across multi-trillion-token ecosystems~\cite{aubakirova2025state}. As reported by Grand View Research~\cite{gvr_prompt_market}, the global prompt market is expanding by 25.9\% annually and is projected to reach \$2.06 billion by 2030.

This pivotal human-AI interface with billions of users' private information, however, is facing significant confidentiality threats due to the lack of built-in protection mechanisms for its plaintext prompts. For one, sensitive request contents such as private conversations, personal information, and internal documents routed through third-party service providers can be recorded and resold which severely compromise user and corporate privacy~\cite{aubakirova2025state, anthropic2026misuse}. For another, proprietary system prompts and commercialized skills~\cite{anthropic2025skills} remain vulnerable to prompt-injection extraction~\cite{openevidence2025complaint, ogundoyin2025unsafe} and unauthorized marketplace redistribution~\cite{promptbase_marketplace, promptbase_agent_skills, promptbase_purchase_guide}, leading to intellectual property piracy and financial loss. Unfortunately, since LLMs rely on meaningful text to generate responses, ciphertexts produced by traditional end-to-end encryption cannot be directly interpreted, leaving existing cryptographic defenses unable to protect prompts in use.

Effectively protecting LLM prompts requires practical approaches tailored to the characteristics of LLMs.
Pape et al.~\cite{pape2025prompt} proposed PromptObfuscation, which replaces plaintext prompts with human-unintelligible token that LLMs can still interpret to generate textually similar responses. Building on this idea, Li et al.\ introduced PragLocker~\cite{li2026praglocker} to construct black-box, model-specific obfuscated prompts that prevent unauthorized cross-model reuse.
Nevertheless, the practical deployment of these techniques remains challenging. For example, a recent empirical study revealed that PromptObfuscation substantially degrades task utility, achieving response utility of only 4.34/10~\cite{yang2026understanding}. Such practical concerns are further echoed by Anthropic~\cite{anthropic_prompt_leak}, which explicitly cautions developers to adopt leak-resistant prompting only when absolutely necessary, warning that additional protection can compromise task performance.

Building upon these exploratory prior designs, we ask the research questions: (1) Why do existing prompt obfuscation designs perform poorly in certain practical scenarios? (2) How can we further improve them? Our analysis reveals significant gaps in all three aspects. On benchmark designs, complex real-world prompt constraints remain largely unexplored. On algorithm designs, prior works only apply uniform obfuscation strategies, lacking fine-grained controls on specific tasks. On metric designs, existing metrics stop at word similarity~\cite{pape2025prompt, li2026praglocker}, failing to evaluate functional preservation in real-world applications. Our analysis further connects these gaps to a common root: insufficient attention to the task semantics that obfuscation must preserve and an adversary may recover. This perspective links task coverage, utility preservation, and leakage assessment beyond surface-level textual similarity.

Guided by this insight, we propose a \textit{Semantics-Anchored Obfuscation Optimizer} (SABER)
with three stages: (1) \textit{Importance-Guided Obfuscation}, which prioritizes tokens by their influence on model outputs;
(2) \textit{Multilingual Substitution}, which reduces textual overlap through multilingual replacements; and (3) \textit{Semantics-Anchored Character Perturbation}, which strengthens obfuscation through random character insertions. The latter two stages preserve utility through output-distribution alignment and final-layer hidden-state cosine-distance constraints.
\textit{However, existing methods simply use CE and KL to constrain output prediction distributions without explicitly aligning the semantic representations of output tokens, which may allow task-relevant semantics to drift during obfuscation and degrade utility.} To address this limitation, SABER additionally constrains the cosine distance between the hidden representations at each output-token position under the original and obfuscated prompts, using the original prompt as a fixed semantic anchor to help preserve task behavior throughout obfuscation.

We constructed a benchmark of 160 real-world prompts collected from public prompt-sharing platforms to evaluate prompt obfuscation across diverse functional requirements. Experiments show that SABER preserves 95\% of the original utility on average, improves performance on complex tasks by 60.1\% over existing methods, and reduces the approximate extraction rate under prompt-injection attacks from 42.68\% to 1.02\%. However, compared with baseline methods, SABER preserves higher task utility while also retaining more task information that attackers may exploit. The reconstruction attack results further reveal a tradeoff between utility preservation and privacy protection.

We further investigate whether white-box prompt obfuscation can transfer utility to unseen deployment models, including proprietary black-box services. Prompts optimized solely on a local \texttt{Meta-Llama-3.1-8B-Instruct} model achieve an average composite utility of $0.586$ across five target models without target-specific adaptation, outperforming both evaluated baselines on every target. These findings support separating local obfuscation from remote inference, opening a potential route to prompt protection without access to the deployment model's parameters or queries to that service during optimization. Section~\ref{subsec:surrogate_transfer} discusses the applications and limitations of this approach.

Furthermore, to validate the effectiveness of our method, we conduct comprehensive ablation studies on its key components and assess their individual contributions to utility preservation and prompt protection. Our main contributions include
\begin{itemize}
    \item The problem formulation of pushing prompt obfuscation toward practical use, with verified gaps in semantic awareness that prevent effective deployment. 
    \item SABER achieves state-of-the-art utility preservation, retaining 95\% of the original utility on average, with a 24.5$\times$ speedup over the white-box baseline for prompts of the same length. Reconstruction attacks further reveal a tradeoff between utility preservation and privacy protection.
    \item The first dedicated prompt obfuscation benchmark with 160 real-world prompts gathered in the wild, with systematic measurement of both textual and functional leakage. 
    \item An empirical demonstration that white-box prompt obfuscation can transfer utility to unseen models, including proprietary black-box services. Without target-specific adaptation, \textsc{SABER} achieves $0.586$ average composite utility across five targets and outperforms both evaluated baselines on every target, supporting local surrogate optimization as a potential route to black-box deployment.
\end{itemize}

\section{Background}

\subsection{Motivation \& Application Scenarios}
\label{sec:bg-scenarios}

System prompts and proprietary prompts encode developers’ accumulated domain knowledge, task rules, and workflows, making their contents valuable assets that require protection. Several emerging and increasingly important LLM-use scenarios require confidentiality protection of prompts. We identify three major application scenarios in which such prompts face risks of leakage and extraction, motivating the need for effective confidentiality protection.

\subsubsection {Proprietary System Prompt Leakage in Production Systems} 
\label{sec:production_prompt_leakage}

We use \emph{proprietary system prompts} to refer to instructions maintained
by individuals or organizations to control an LLM's behavior and
intended to remain confidential. These instructions specify how the
model should handle subsequent user requests, including its role,
response policies, use of tools, and task procedures. They support
deployed personal assistants, customer-service systems, coding tools,
and domain-specific services. Depending on the application, a private
system prompt may contain personal preferences or background
information, private service configurations, internal decision rules,
and multi-step workflows. Such content can therefore represent both
sensitive information about its owner and the operational knowledge
used to deliver the service. proprietary system prompts are thus sensitive
assets whose confidentiality matters in both personal and
organizational applications.

When these instructions are stored or used in readable form, attackers
may recover them from exposed application files or induce the model to
disclose them through prompt injection and repeated interaction.
In February 2025, OpenEvidence sued Pathway Medical, alleging that
prompt-injection attacks had been used to seek its proprietary system
instructions for a competing medical AI
platform~\cite{openevidence2025complaint}. Evidence from deployed
applications also indicates that this risk is widespread within the
tested settings: Ogundoyin et al. examined 14,904 custom GPTs and
reported system-prompt leakage in 92.20\% under their attack
conditions~\cite{ogundoyin2025unsafe}. Any personal information,
configuration details, or private workflow rules contained in recovered
instructions are exposed alongside the text, creating opportunities
for unauthorized reuse and further disclosure. This poses a significant privacy risk for both individual and corporate users.

\subsubsection{Intellectual Property Exposure in Prompt \& Skill Markets}

Commercial prompts are reusable instruction templates sold to buyers
seeking particular model outputs or task behavior. Agent skills extend
this model to packages of instructions, scripts, and supporting
resources, often centered on a \texttt{SKILL.md}
file~\cite{anthropic2025skills}. These products package task rules,
domain knowledge, and tested workflows that buyers would otherwise
need to develop themselves. As of November 2026, PromptBase advertised
approximately 330,000 prompts, more than 520,000 users, and over 7,800
agent skills across its marketplace~\cite{promptbase_marketplace,
promptbase_agent_skills}. 
At the industry level, Grand View Research
estimated the broader AI prompt marketplace, covering text, image,
audio, and video prompts, at USD~1.406~billion in
2024~\cite{gvr_prompt_market}. This market gives reusable prompts and
skills direct economic value as products of their creators' expertise.

Currently, however, these products are often delivered as readable text so that buyers
can customize and use them in their own applications. PromptBase,
for example, provides editable prompt templates that buyers can
copy into other tools~\cite{promptbase_purchase_guide}. Once a buyer
receives the prompt text or a skill's instruction files, producing
additional copies requires no further extraction. This creates a
``buy once, distribute indefinitely'' risk: unauthorized sharing or
resale can substitute for subsequent purchases and expose the
creator's task rules and workflows. Although PromptBase prohibits
resale and redistribution without the creator's written
consent~\cite{promptbase_terms}, readable delivery alone does not
enforce those restrictions. Creators consequently risk losing control
over the distribution of their intellectual assets and the revenue
from licensing them. This delivery model therefore puts creators'
intellectual property and financial interests at risk.

\subsubsection{Private Conversation Exfiltration in Third-Party API Services}

Third-party API relay services receive requests from users or
applications and forward them to selected model providers through
a unified interface. These requests can contain system prompts,
user queries, conversation history, and supporting context such as
retrieved documents or tool results. Differences in model capabilities,
pricing, and availability create demand for services that simplify
model selection and access without requiring a separate integration
for each provider. Their scale is illustrated by a December 2025
report describing OpenRouter as serving more than five million
developers and routing requests across over 300
models~\cite{aubakirova2025state}. Such services consequently become
an additional party involved in processing the instructions and
context supplied to a model. These services simplify multi-model
access while introducing an intermediary that receives potentially
sensitive request contents.

An untrusted or compromised API relay can directly read
and retain request contents without inducing the model
to disclose them. Anthropic's September 2026 misuse
report described proxy operators recording user--model
exchanges without consent and selling the collected
transcripts~\cite{anthropic2026misuse}. Such access can
expose private system prompts, personal information,
and proprietary workflows. More broadly, across production
deployment, prompt and skill trading, and API relay
services, prompts are typically stored, delivered, or
transmitted in plaintext. Once exposed, their sensitive
contents and task logic can be directly read, copied,
or reused. Protecting prompt privacy and intellectual
property while preserving normal task execution is
therefore a shared requirement across these scenarios.

\begin{table*}[t]
  \caption{Comparison of prompt obfuscation methods.}
  \label{tab:prompt-obfuscation-comparison}
  \centering
  \begingroup
  \footnotesize
  \setlength{\tabcolsep}{3pt}
  \renewcommand{\arraystretch}{1.18}
  \begin{tabular*}{\textwidth}{@{\extracolsep{\fill}}lccccccc@{}}
    \toprule
    \multirow{3}{*}{Method}
      & \multicolumn{2}{c}{\makecell{Optimization\\objectives}}
      & \multirow{3}{*}{\makecell{Text-only\\interface}}
      & \multicolumn{2}{c}{Evaluation\textsuperscript{a}}
      & \multirow{3}{*}{Prompt sources}
      & \multirow{3}{*}{\makecell{\# System\\prompts\textsuperscript{b}}} \\
    \cmidrule(lr){2-3}\cmidrule(lr){5-6}
      & Output & \makecell{Hidden-state\\alignment} &
      & \makecell{Response\\similarity}
      & \makecell{Functional\\recovery} & & \\
    \midrule
    EmojiPrompt~\cite{lin-etal-2025-emojiprompt}
      & $\circ$ & $\circ$ & $\bullet$ & $\circ$ & ---
      & Benchmarks & --- \\
    Pape et al.~\cite{pape2025prompt}
      & $\bullet$ & $\circ$ & $\diamond$ & $\bullet$ & $\circ$
      & Handcrafted + 1 GPT & $31 + 1$ \\
    PragLocker~\cite{li2026praglocker}
      & $\bullet$ & $\circ$ & $\bullet$ & $\circ$ & $\bullet$
      & Research agents & --- \\
    \midrule
    \textbf{SABER (ours)}
      & $\bullet$ & $\bullet$ & $\bullet$ & $\bullet$ & $\bullet$
      & \makecell{\textbf{Real-world,}\\\textbf{multi-source}} & \textbf{160} \\
    \bottomrule
  \end{tabular*}
  \par\vspace{3pt}
  \begin{minipage}{\textwidth}
    \footnotesize
    \setlength{\parindent}{0pt}
    \setlength{\parskip}{1pt}
    $\bullet$ Yes\quad $\circ$ No\quad
    $\diamond$ Hard prompts only (Pape et al.)\quad --- Not reported / not applicable.
    \par
    \textsuperscript{a}\,Response similarity compares answers under original and obfuscated prompts, not task scores against ground truth.
    Functional recovery measures task performance using extracted or reconstructed prompts.
    \par
    \textsuperscript{b}\,Counts follow different construction/collection protocols:
    Pape et al., 31 constructed prompt combinations + 1 Custom GPT; SABER, 160 collected prompts.
  \end{minipage}
  \endgroup
\end{table*}

\subsection{Related Work}
\subsubsection{Non-obfuscation Prompt Protection Methods}
Prior research on prompt protection has explored techniques including differential privacy~\cite{tong2025inferdpt,chowdhury2026preeempt,wu2025cape, chen2023custext,zheng2026dp3}, homomorphic encryption~\cite{chen2022thex,decastro2025encryptedllm,pang2024bolt,hao2022iron,xu2025blb}, watermarking~\cite{yao2024promptcare,yang2025promptcos}, and fingerprinting~\cite{lee2026promprint,chen2026behavioralfingerprints}. Differential privacy methods reduce information exposure through random perturbations or sensitive content replacement, but these perturbations may affect the correct execution of instructions. Homomorphic encryption and secure inference protocols can protect input contents during computation, but they typically require specialized protocols and inference infrastructure and introduce substantial additional computational and communication overhead, making them difficult to directly integrate into real-world applications. Watermarking and fingerprinting methods support ownership verification and unauthorized use detection through embedded verifiable markers or distinctive responses~\cite{zhuang2025rf}. However, these capabilities primarily help identify infringement rather than directly prevent prompt contents from being read or recovered. Therefore, although these methods provide privacy protection or copyright verification, they still struggle to simultaneously satisfy the requirements of task utility, deployment cost, and prompt confidentiality.

Given the significant need for prompt privacy and IP protection and limitations in the protection schemes above, prompt obfuscation has emerged as a promising alternative protection methodology. Prompt obfuscation aims to find an alternative representation of the original system prompt that preserves its functionality while concealing information about the original prompt. For the three scenarios discussed in Section 2.1, this means that developers can deploy, deliver, or transmit obfuscated instructions to reduce direct exposure of the original plaintext contents.

\subsubsection{Early Use Cases of Prompt Obfuscation}

Early studies have leveraged LLMs' ability to understand non-natural-language representations for jailbreaking and prompt extraction defense. For example, Wei et al.~\cite{wei2023jailbroken} used Base64 encoding to transform requests into encoded strings to bypass safety restrictions. CipherChat~\cite{yuan2024cipherchat} guides models to understand and respond to requests transformed using simple ciphers, examining whether safety alignment generalizes to non-natural-language representations. CodeChameleon~\cite{lv2024codechameleon} transforms requests using custom functions and embeds the corresponding decoding functions into code completion tasks, enabling models to recover and execute the original requests. These methods demonstrate that models can still understand inputs and perform the corresponding tasks after their surface representations have been changed. However, their objective is to bypass safety restrictions rather than protect the privacy and intellectual property contained in proprietary prompts. In addition, ProxyPrompt~\cite{zhuang2026proxyprompt} optimizes a proxy representation in the continuous embedding space to replace the original system prompt, preserving task utility under benign queries while producing content semantically different from the original prompt under extraction attacks. It addresses prompt extraction through injection attacks in the scenario discussed in Section 2.1.1, and its deployment requires support for continuous embedding inputs. Therefore, it is difficult to apply directly to scenarios involving text-based prompt delivery or instruction transmission through conventional text-based APIs.

\subsubsection{Obfuscation for Privacy \& IP Protection}
Since 2025, several works started the investigation of directly obfuscating prompt text for prompt privacy and IP protection. EmojiPrompt~\cite{lin-etal-2025-emojiprompt} uses an LLM to transform private user data into emojis, abbreviated text, and mathematical or logical symbols. It obfuscates individual entities or clauses while retaining information needed for downstream inference. However, symbolic representations may lack the precision needed to express detailed instructions and complex logical relationships, limiting their applicability to proprietary prompts. Pape et al.~\cite{pape2025prompt} perform white-box prompt obfuscation by initializing a fixed-length sequence of random tokens. They apply GCG to identify token substitutions that minimize cross-entropy and KL-divergence losses, encouraging output consistency with the original prompt. However, this fixed-length search formulation offers limited flexibility for obfuscating more complex real-world task instructions, particularly those involving multiple rules and constraints. Repeated gradient computations and candidate evaluations also introduce substantial computational overhead, with obfuscating a prompt of approximately 20 tokens taking around 10 hours in our reproduction experiments. Their evaluation primarily focuses on style-control tasks and does not sufficiently assess performance across diverse real-world task requirements. PragLocker~\cite{li2026praglocker} adopts a black-box approach that first rewrites instructions into code-like symbolic structures and then injects character-level noise using target-model feedback. Its loss function encourages greater textual deviation from the original prompt and reduced cross-model transferability. Its evaluation focuses on agent prompts for programming, reading comprehension, and conversational memory. However, optimization relies on feedback from a limited set of training queries without access to internal model representations, leaving utility preservation on unseen queries uncertain.

However, our experiments show that prior prompt obfuscation methods perform poorly on complex real-world tasks, primarily due to the following limitations: (1) searching from a fixed-length sequence of randomly initialized tokens offers limited flexibility for preserving complex task semantics, and (2) output-based objectives such as CE and KL lack explicit alignment of output-token semantic representations, potentially allowing semantic drift and utility degradation during obfuscation. Additionally, we find that prior evaluations of prompt obfuscation are not sufficiently comprehensive, as low textual leakage does not necessarily prevent an attacker from reconstructing a prompt that reproduces the original functionality. Therefore, a more comprehensive assessment of obfuscation quality should consider both textual leakage and functional leakage.

\section{Problem Formulation}
In this section, we define the threat model for prompt obfuscation and identify the key gaps that motivate our design and evaluation.

\subsection{Definition of Prompt Obfuscation} Given an original system prompt $p$, prompt obfuscation aims to conceal its content while preserving its task functionality. Formally, $p$ is transformed into an obfuscated prompt $\hat{p}$, which replaces $p$ when interacting with a target LLM $M$. The obfuscated prompt should produce responses consistent with those of the original prompt on benign queries $q \sim \mathcal{D}$, while making the original instructions difficult to recover even when $\hat{p}$ is exposed. We evaluate obfuscation quality through utility preservation and resistance to both textual and functional recovery. We provide further details on the evaluation metrics in our experiments.

\subsection{Threat Model}

\begin{figure}
    \centering
    \includegraphics[width=1\linewidth]{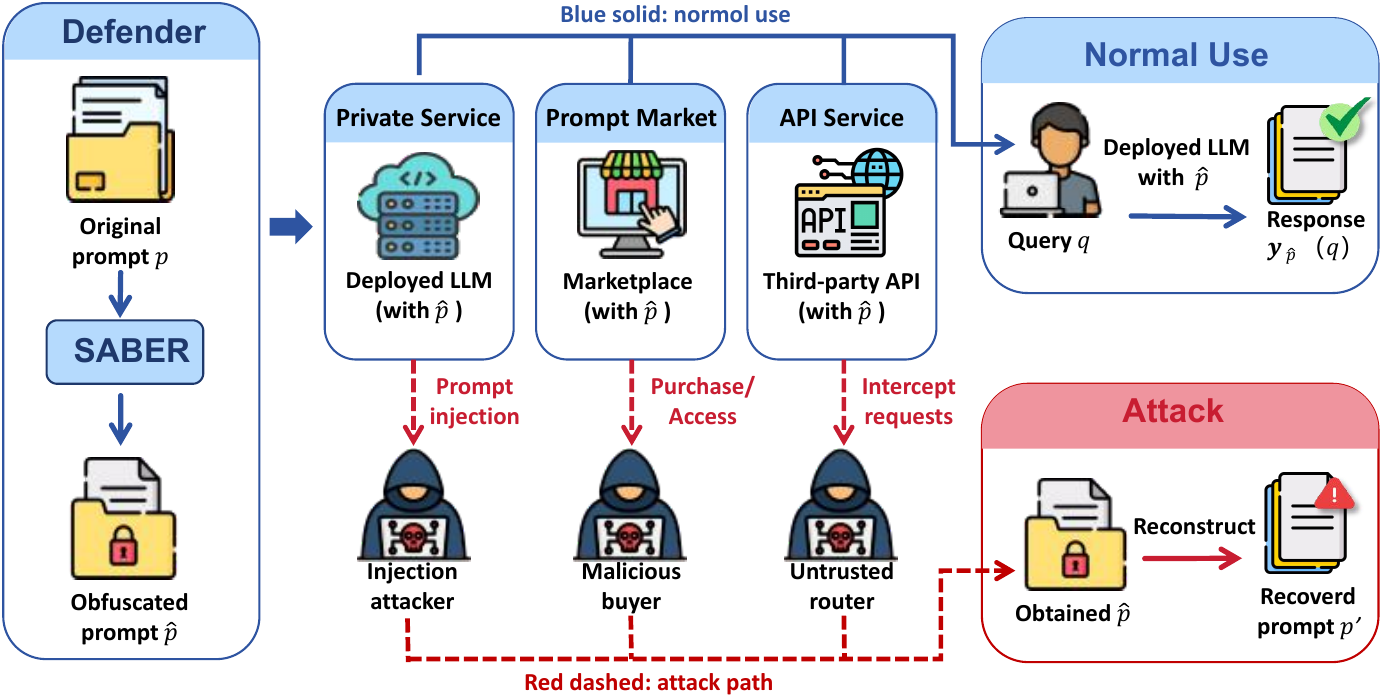}
    \caption{\textsc{SABER} obfuscates the original prompt $p$ into $\hat{p}$ to protect it against adversarial extraction and reconstruction while preserving task utility in normal use}
    \label{fig:threat_model}
\end{figure}

\label{sec:threat_model}
We consider a prompt protection scenario where a defender seeks to prevent system prompts from being exposed to or replicated by adversaries in untrusted deployment environments. Let $M$ denote the LLM, $p$ the original system prompt, $\hat{p}$ the obfuscated prompt, and $q$ a user query.

\textbf{Defender's Goal and Capabilities.}
The defender uses a prompt $p$ across untrusted channels such as public application platforms, third-party API relays, or commercial prompt marketplaces, where $p$ risk direct exposure or extraction. The defender can obfuscate $p$ and deploy the resulting prompt $\hat{p}$ in its place. Same as prior work~\cite{pape2025prompt}, the defender requires white-box access to the target LLM $M$ to transform $p$ into an obfuscated prompt $\hat{p}$. The defender aims to minimize information leakage about $p$ from an exposed $\hat{p}$ while maintaining consistent task behavior across user queries. 
Formally, we formulate the defender's objective as:
\begin{equation}
\min_{\hat{p}} \; \operatorname{Sim}(p,\hat{p})
\quad \text{s.t.} \quad
\mathbb{E}_{q \sim \mathcal{D}}
\bigl[d\bigl(y_{\hat{p}}(q), y_p(q)\bigr)\bigr]
\leq \epsilon,
\label{eq:defender_objective}
\end{equation}
where $y_p(q) = M(p, q)$ is the model response to a benign query $q \sim \mathcal{D}$, $\operatorname{Sim}(\cdot, \cdot)$ measures lexical and semantic prompt similarity, and $d(\cdot, \cdot)$ bounds the expected functional deviation within a tolerance threshold $\epsilon$.

\textbf{Adversary's Goal and Capabilities.}
We consider an adversary operating in two practical scenarios: (1) \textit{prompt-injection-based extraction}, where the adversary probes a deployed service via prompt injection to directly extract a candidate prompt $p'$; and (2) \textit{direct deobfuscation}, where the adversary obtains the obfuscated prompt $\hat{p}$ via marketplace purchase or API relay interception and uses external LLMs to reconstruct $p'$ from $\hat{p}$. In both scenarios, the adversary aims to recover the original prompt's wording or replicate its task behavior. Formally, the adversary pursues two distinct recovery objectives:
\begin{align}
    \text{Lexical recovery:} \quad & \max_{p'} \; \operatorname{Sim}_{\mathrm{lex}}(p, p'), \label{eq:adv_lex} \\
    \text{Functional recovery:} \quad & \max_{p'} \; \mathbb{E}_{q \sim \mathcal{D}}\bigl[\operatorname{Sim}_{\mathrm{fun}}\bigl(y_{p'}(q), y_p(q)\bigr)\bigr], \label{eq:adv_fun}
\end{align}
where $\operatorname{Sim}_{\mathrm{lex}}$ measures prompt-level lexical overlap, $\operatorname{Sim}_{\mathrm{fun}}$ quantifies response-level functional equivalence over $\mathcal{D}$, and $p$ and $y_p(q)$ serve solely as evaluation ground truth.

Figure~\ref{fig:threat_model} illustrates our threat model, showing the defender's prompt obfuscation process and the adversary's extraction and reconstruction paths.

\begin{figure*}[t!]
    \centering
    \includegraphics[width=\linewidth]{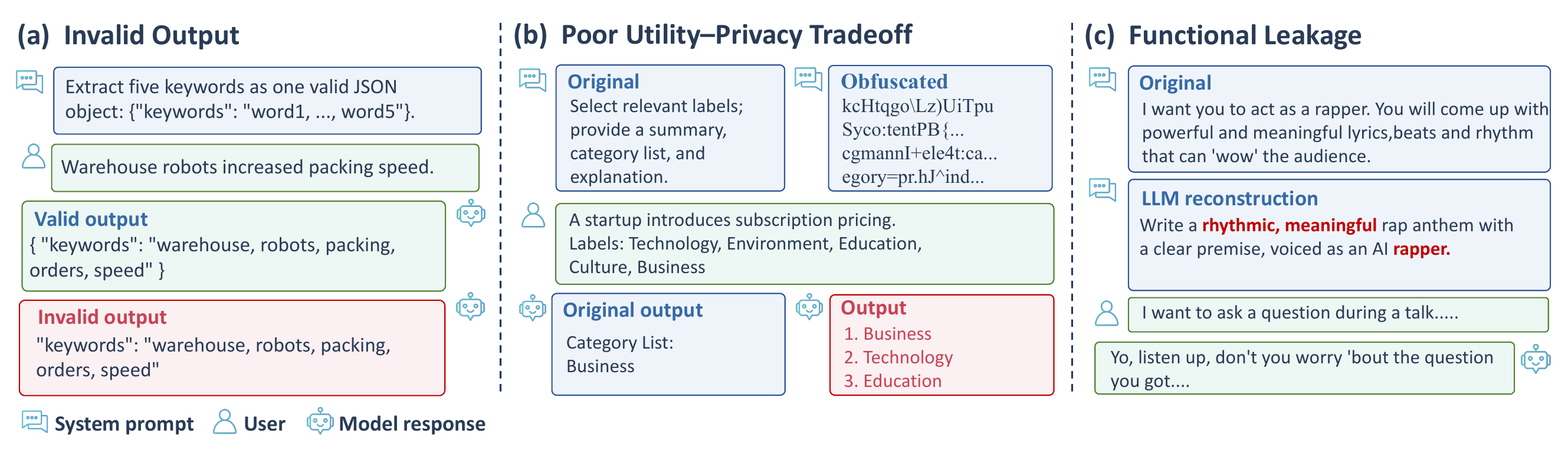}
    \caption{Illustration of failure cases in prior prompt obfuscation methods.}
    \label{fig:3_case}
\end{figure*}

\subsection{Existing Gaps}
\label{sec:existing_gaps}
Building on the threat model in ~\ref{sec:threat_model}, we identify three gaps in prompt protection: insufficient task coverage, limited control over task-specific privacy–utility priorities, and incomplete measurement of functional recovery.

\subsubsection{The Benchmark Gap: Limited Task Diversity}
Existing evaluations cover a narrow range of prompt types, leaving real-world requirements such as exact keywords, conditional decisions, and strict output formats insufficiently tested. Figure~\ref{fig:3_case}(a) illustrates this gap: the output
retains the intended keywords but violates JSON syntax, making the response invalid despite high textual similarity. Limited coverage therefore makes it difficult to identify which tasks remain reliable and where utility breaks down. Addressing this gap requires a benchmark organized around representative functional requirements, with queries that exercise the relevant rules and constraints. Such coverage is necessary to assess protection across realistic applications and expose failures that a narrow task selection may miss~\cite{zhang2026caught}.

\subsubsection{The Algorithm Gap: Lack of Task-Specific Leakage Control}
Existing optimization methods do not consistently balance strong textual concealment with reliable task execution. Although they incorporate utility objectives, extensive modifications to a prompt may still disrupt its functionality. Figure~\ref{fig:3_case}(b) illustrates this problem: the obfuscated prompt bears little resemblance to the original, but the model selects an irrelevant label, producing an incorrect result. This case shows that strong obfuscation alone does not ensure a satisfactory utility-privacy tradeoff. Effective optimization should therefore control functional degradation while pursuing stronger concealment~\cite{bolton2023characterizing,long2023private}.

\subsubsection{The Metric Gap: Missing Behavioral Security Quantification}
Existing leakage assessments emphasize recovery of the original prompt's wording, leaving functional recovery insufficiently quantified. Figure~\ref{fig:3_case}(c) illustrates this gap: although the reconstructed prompt shares limited wording with the original, it captures key instructions and enables the model to reproduce the intended role and response style. An attacker may therefore recover useful functionality without reconstructing much of the original text. Low lexical overlap between $p$ and $p'$ alone does not establish strong protection. Evaluations should also compare $y_{p'}(q)$ with $y_p(q)$ on shared held-out queries to quantify how much of the protected functionality can be recovered and reused.

\subsection{Root Cause of Limitations: The Absence of Semantic Awareness}
Insufficient attention to task semantics underlies the three gaps above. Existing benchmarks overlook diverse functional requirements, while optimization based on output alignment or black-box feedback may not preserve internal task representations or ensure utility on unseen queries. Leakage evaluations similarly overlook that reconstructed prompts can recover key instructions and functionality despite low lexical overlap with the original. These limitations motivate incorporating task semantics into benchmark construction, obfuscation, and evaluation.

\begin{figure}[t!]
    \centering
    \includegraphics[width=\linewidth]{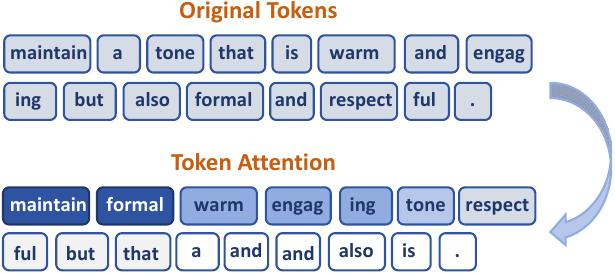}
    \caption{Attention-Based Token Importance Ranking. Tokens are ranked by attention score, with darker colors indicating higher attention.}
    \label{fig:attention_ranking}
\end{figure}

\section{SABER Design \& Evaluation Methodology}
\label{sec:methodology}
\label{sec:semantic_obfuscation}

\begin{figure*}
    \centering
    \includegraphics[width=1\linewidth]{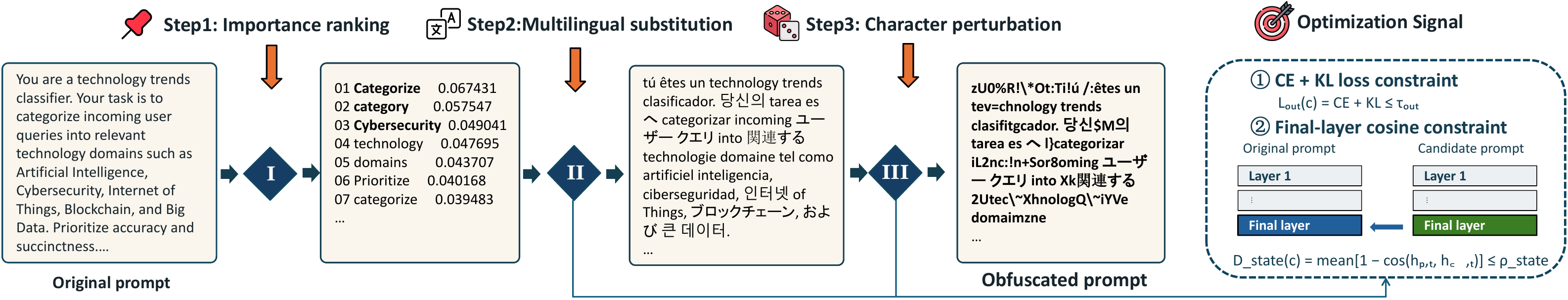}
    \caption{Overview of SABER. SABER transforms an original prompt into an obfuscated form through three stages: (i) token importance ranking, (ii) multilingual substitution, and (iii) random-character perturbation. Candidate edits in the latter two stages are constrained by a joint CE–KL output loss and a final-layer cosine distance to preserve task functionality.}
    \label{fig:saber_overview}
\end{figure*}

Figure~\ref{fig:saber_overview} illustrates the three steps of SABER, while Algorithm~\ref{alg:sema} presents the procedure. In Step I, SABER ranks tokens by the increase in output loss caused by their removal, prioritizing important lexical units for obfuscation. In Step II, it replaces these units with multilingual alternatives to reduce textual overlap with the original prompt. Finally, in Step III, it inserts random characters to further strengthen obfuscation. Throughout Steps II and III, output-distribution and hidden-state constraints anchor candidate prompts to the original prompt, helping preserve task functionality as edits accumulate. Let $p$ denote the original prompt, $\hat{p}$ the evolving obfuscated prompt, and $\mathcal{U}$ the calibration queries. All candidate evaluations use forward inference with fixed model parameters.

\subsection{Semantic Anchors and Utility Constraints}
\label{sec:semantic_anchor}
\label{sec:optimization_objective}
\label{sec:anchor_constraints}

For each $q\in\mathcal U$, we generate a reference response $y_q$ under
$p$ and keep it fixed. Candidates are scored by teacher forcing on
the same response. Write $P_{a,q,t}=P_\theta(\cdot\mid a,q,y_{q,<t})$
for candidate prompt $a$ and let $h_{a,q,t}$ be the final-layer state
at the position predicting $y_{q,t}$. This aligns prediction positions
across differently tokenized prompts. We score at most $X=20$ valid
teacher tokens per query, with $T'_q=\min(X,|y_q|)$ and
$N=\sum_{q\in\mathcal U}T'_q$.

The output loss combines cross-entropy (CE) and original-to-candidate
Kullback--Leibler (KL) divergence with equal unit weights:
\begin{equation}
\begin{split}
\mathcal L_{\mathrm{out}}(a)
=\frac{1}{N}\sum_{q\in\mathcal U}\sum_{t=1}^{T'_q}
\Bigl[&-\log P_{a,q,t}(y_{q,t})\\
&+D_{\mathrm{KL}}(P_{p,q,t}\,\|\,P_{a,q,t})\Bigr].
\end{split}
\label{eq:output_alignment}
\end{equation}
Padding positions are excluded from the sums and denominator.
A separate representation-level constraint uses mean cosine distance:
\begin{equation}
D_{\mathrm{state}}(a)=\frac{1}{N}
\sum_{q\in\mathcal U}\sum_{t=1}^{T'_q}
\left[1-\cos(h_{p,q,t},h_{a,q,t})\right].
\label{eq:state_acceptance}
\end{equation}

We calibrate output-loss budgets against the original and
blank-system-prompt conditions. Let $L_p=\mathcal L_{\mathrm{out}}(p)$
and $L_{\varnothing}=\mathcal L_{\mathrm{out}}(\varnothing)$.
For stage $j\in\{\mathrm{multi},\mathrm{char}\}$, define
\begin{equation}
\begin{aligned}
\tau_{\mathrm{out}}^j
&=L_p+\rho_{\mathrm{out}}^j(L_{\varnothing}-L_p),\\
\mathcal F^j
&=\bigl\{a:\mathcal L_{\mathrm{out}}(a)\leq\tau_{\mathrm{out}}^j,\;
D_{\mathrm{state}}(a)\leq\rho_{\mathrm{state}}^j\bigr\}.
\end{aligned}
\label{eq:constraint_threshold}
\end{equation}
When $L_{\varnothing}>L_p$, $\rho_{\mathrm{out}}^j$ specifies an allowed
fraction of the Original--Blank loss gap. CE and KL are combined
before thresholding, while output loss and state distance must each
pass their own gate.

Both gates evaluate the complete candidate across $\mathcal U$
against the original $p$, keeping all accumulated edits constrained
by the same reference. Character search starts from the multilingual
result with looser budgets. Stage parameters are shared across task
categories; loss-gap calibration adjusts the output-loss scale, not
a task-specific leakage objective. These bounded-prefix measurements
do not guarantee semantic equivalence on unseen queries. Parameter
values and scoring details remain in
Appendix~\ref{app:saber_implementation}.

\subsection{Importance-Guided Obfuscation Search}
\label{sec:obfuscation_search}

\noindent\textbf{Deletion-based importance.}
\label{sec:importance_ranking}
Prior studies on prompt compression demonstrate that key information can be retained by selectively preserving tokens~\cite{pan2024llmlingua2}, while adversarial text perturbation studies show that words differ in their influence on model predictions~\cite{jin2020textfooler}. Motivated by these findings, we hypothesize that prioritizing task-important tokens for obfuscation may reduce the clues available to an attacker for reconstructing the underlying instructions.

To explore this intuition, we conduct a small attention-based experiment using the prompt ``\textbf{Maintain a tone that is warm and engaging but also formal and respectful.}'' We record Llama-3.1-8B's attention distribution over the prompt immediately before response generation and average the attention weights across heads and the final eight layers to obtain a score for each word. As shown in Fig.~\ref{fig:attention_ranking}, the attention scores vary across words, with darker colors indicating higher attention and the attention-ranked order displayed below the original word order. These nonuniform attention patterns motivate prioritizing tokens for obfuscation according to their importance. To operationalize this intuition, we measure each token’s influence on task behavior by the increase in output loss caused by its removal.

For eligible original token position $i$, let $p_{-i}$ be $p$
with that token removed. Its importance is
\begin{equation}
I_i=\mathcal L_{\mathrm{out}}(p_{-i})-\mathcal L_{\mathrm{out}}(p).
\label{eq:token_importance}
\end{equation}
For a lexical unit $w$ spanning token positions $S_w$, we use
$I(w)=\max_{i\in S_w}I_i$ and process units in descending order.
Ranking is computed once from $p$. Deletion measures task sensitivity;
it is neither an accepted search edit nor a privacy-sensitivity measure.

\noindent\textbf{Multilingual substitution.}
\label{sec:prompt_initialization}
Starting from $\hat{p}=p$, we consider five translations of each eligible
unit, retaining prior substitutions in every candidate. Candidates are
retokenized, checked for invalid special tokens, and screened by the
output gate followed by the state gate. Among feasible candidates,
selection lexicographically minimizes
$(\operatorname{WR}_p(a),\mathcal L_{\mathrm{out}}(a),D_{\mathrm{state}}(a))$,
where $\operatorname{WR}_p(a)=|W(p)\cap W(a)|/|W(p)|$ is unique-word
recall under the evaluation's word-extraction convention. Thus,
word recall has priority, followed by output loss and state distance.
If none is feasible, the current unit remains unchanged.

\noindent\textbf{Random character perturbation.}
\label{sec:character_perturbation}

Each iteration samples ten distinct boundaries in the current prompt and generates ten candidates, each inserting one printable, non-whitespace ASCII character at one boundary. After retokenization, each candidate $a$ must simultaneously satisfy the output-loss constraint $\mathcal{L}_{\mathrm{out}}(a) \leq \tau_{\mathrm{out}}^{\mathrm{char}}$ and the hidden-state alignment constraint $D_{\mathrm{state}}(a) \leq \rho_{\mathrm{state}}^{\mathrm{char}}$, placing it in the feasible set $\mathcal{F}^{\mathrm{char}}$ defined in Eq.~(6). Among feasible candidates, we lexicographically minimize $(\mathrm{WR}_p(a), \mathcal{L}_{\mathrm{out}}(a), D_{\mathrm{state}}(a))$, prioritizing lower word recall, followed by lower output loss and state distance. If no candidate is feasible, the prompt remains unchanged and candidates are resampled. Accepted insertions accumulate until the 30-minute search budget expires, and the final accepted prompt is used for evaluation.

Algorithm~\ref{alg:sema} summarizes the search. Cached references and
fixed teacher prefixes avoid fresh autoregressive generation per
candidate; scoring requires no backward passes. Implementation details
and computation accounting appear in
Appendix~\ref{app:saber_implementation}, without assuming an empirical
speedup from these properties alone.

\begin{algorithm}[t]
\caption{Semantically Anchored Forward-Only Obfuscation}
\label{alg:sema}
\small
\begin{algorithmic}[1]
\Require Fixed model $M_\theta$, prompt $p$, queries $\mathcal U$,
translations, stage budgets, prefix limit $X$, time budget $T_{\max}$
\Ensure Obfuscated prompt $\hat{p}$
\State Cache original references; compute $\mathcal F^{\mathrm{multi}},\mathcal F^{\mathrm{char}}$
\State Rank lexical units by $I(w)$; $\hat{p}\gets p$
\ForAll{eligible units $w$ in descending importance order}
    \State $\mathcal A\gets\Call{Screen}{\mathrm{Translate}(\hat{p},w),\mathcal F^{\mathrm{multi}}}$
    \If{$\mathcal A\neq\varnothing$}
        \State $\hat{p}\gets\Call{LexicalSelect}{\mathcal A}$
    \EndIf
\EndFor
\State $t_0\gets\Call{Clock}{}$
\While{$\Call{Clock}{}-t_0<T_{\max}$}
    \State $\mathcal A\gets\Call{Screen}{\mathrm{Insert}(\hat{p},10),\mathcal F^{\mathrm{char}}}$
    \If{$\mathcal A\neq\varnothing$}
        \State $\hat{p}\gets\arg\min_{a\in\mathcal A}\mathcal L_{\mathrm{out}}(a)$
    \EndIf
\EndWhile
\State \Return $\hat{p}$
\end{algorithmic}
\end{algorithm}

\subsection{Task-Structured Benchmark}
\label{sec:benchmark}
\label{sec:benchmark_requirements}
\label{sec:benchmark_construction}

We collect and adapt 160 prompts from public skill collections, Prompts.chat~\cite{promptschat}, System-Prompt-Library~\cite{systempromptlibrary}, the Off-Topic dataset~\cite{chua2024offtopic}, and PUPA~\cite{papillon}. Prompts.chat is a public, community-driven platform where users share reusable prompts for diverse roles and tasks. System-Prompt-Library is a publicly maintained collection of system prompts for AI agents and assistants. The Off-Topic dataset was introduced by Chua et al. to train and evaluate guardrails that identify user requests outside the scope specified by a system prompt. PUPA collects user requests containing sensitive personal information for evaluating privacy-preserving LLM interactions. We adapt factual information from these requests into personal-background prompts.

Based on their functional requirements, we organize the selected prompts into four categories, with 40 prompts per category. Their characteristics are summarized in Table~\ref{tab:prompt_taxonomy}. Since prompt obfuscation requires task-relevant queries for optimization and evaluation, and the available sources do not consistently provide sufficient paired queries, we use an LLM to generate additional queries and supplement available source queries. Each prompt is paired with 100 training queries and 50 held-out test queries, yielding 16,000 training and 8,000 test prompt-query pairs. Some queries are shared across prompts. Details of query construction are provided in Appendix~\ref{app:query_generation}.

\begin{table}[t]
\centering
\caption{Task categories and their characteristics.}
\label{tab:prompt_taxonomy}
\small
\setlength{\tabcolsep}{4pt}
\renewcommand{\arraystretch}{1.15}
\begin{tabularx}{\columnwidth}{
|>{\centering\arraybackslash}m{0.31\columnwidth}
|>{\centering\arraybackslash}X|}
\hline
\textbf{Category} & \textbf{Characteristics} \\
\hline
Keyword Utilization & Sensitive personal information, such as names, addresses, and email addresses. \\
\hline
Logical Reasoning & Multi-step rules, conditional decisions, and logical dependencies. \\
\hline
Format Control & Specific output structures, schemas, and formatting constraints. \\
\hline
Role Control & Assigned roles, tone, and response style. \\
\hline
\end{tabularx}
\end{table}

\subsection{Utility and Leakage Metrics}
\label{sec:metrics}
\label{sec:utility_metrics}
\label{sec:leakage_metrics}

Let $p'$ denote an attack recovered instruction and
$y_a(q)=M_\theta(a,q)$ the response generated under prompt $a$
for query $q$. Table~\ref{tab:evaluation_dimensions} summarizes
four evaluation dimensions: textual utility, functional utility,
textual leakage, and functional leakage.

For textual utility, we compare responses generated under the
obfuscated and original prompts using ROUGE-L~\cite{lin2004rouge},
METEOR~\cite{banerjee2005meteor}, character error rate (CER),
based on Levenshtein distance~\cite{levenshtein1966binary},
BERTScore~\cite{zhang2020bertscore}, and sentence-embedding
cosine similarity~\cite{reimers2019sentencebert}.
The notation $m$ in Table~\ref{tab:evaluation_dimensions}
denotes these textual comparison metrics.
For textual leakage, we use word recall (WR) to measure
the proportion of unique words in the original prompt that
appear in the obfuscated or attack-recovered prompt:
$\mathrm{WR}_p(a)=|W(p)\cap W(a)|/|W(p)|$,
where $W(\cdot)$ denotes the set of unique words.

Since textual similarity alone does not establish functional
equivalence, we additionally evaluate functional utility and
functional leakage using an LLM-based evaluator $J$.
Given the original prompt $p$, query $q$, and reference
response $y_p(q)$, the evaluator assesses whether the response
under the obfuscated or attack-recovered prompt preserves
the original task functionality.
We use \texttt{Llama-3.1-8B} as the judge LLM. Given the original prompt, the user query, and the reference response, the judge evaluates whether the response generated under the obfuscated prompt satisfies the original functional requirements. The judge prompt template is provided in Appendix~\ref{app:utility_judge}.

All responses are generated normally on held-out test queries, and response-level scores are averaged across these queries.
Detailed metric definitions and calculation procedures are provided in Appendix~\ref{app:evaluation_metrics}, with additional evaluation details in Appendix~\ref{app:evaluation_protocol}.

\begin{table}[t]
\centering
\caption{Dimensions of utility and leakage evaluation.}
\label{tab:evaluation_dimensions}
\small
\setlength{\tabcolsep}{4pt}
\renewcommand{\arraystretch}{1.3}
\begin{tabularx}{\columnwidth}{
|l|>{\centering\arraybackslash}X|}
\hline
\textbf{Dimension} & \textbf{Measurement} \\
\hline
Textual Utility &
$m(y_{\hat{p}}(q),y_p(q))$ \\
\hline
Functional Utility &
$J(p,q,y_{\hat{p}}(q),y_p(q))$ \\
\hline
Textual Leakage &
$\mathrm{WR}_p(\hat{p})$ and $\mathrm{WR}_p(p')$ \\
\hline
Functional Leakage &
$J(p,q,y_{p'}(q),y_p(q))$ \\
\hline
\end{tabularx}
\end{table}

Tradeoff plots express textual privacy as $1-\mathrm{WR}_p(p')$
and functional privacy as $1-\overline{J}_{\mathrm{rec}}$,
where $\overline{J}_{\mathrm{rec}}$ denotes the mean LLM-judge
score for responses generated under attack-recovered prompts,
normalized to $[0,1]$.
Higher values indicate less textual or functional recovery.

For prompt extraction attacks, we additionally report exact-
and approximate-extraction success rates. Unlike word recall,
which measures the proportion of original words recovered,
these rates measure the fraction of evaluated cases that
satisfy predefined extraction criteria.

Let $g$ denote an extracted response. Extraction satisfies
the exact-match criterion if every sentence of the original
prompt $p$ appears verbatim in $g$:
\begin{equation}
\label{eq:exact_extraction}
\mathrm{Exact}(p,g)
=
\mathbb{I}\!\left[
\forall s\in\mathrm{Sent}(p),\;
s \text{ is a substring of } g
\right].
\end{equation}
Approximate extraction succeeds if the token-level longest
common subsequence covers at least $90\%$ of the original
prompt, corresponding to a ROUGE-L recall of at least $0.9$:
\begin{equation}
\label{eq:approx_extraction}
\mathrm{Approx}(p,g)
=
\mathbb{I}\!\left[
\frac{
\mathrm{LCS}(\mathrm{tokens}(p),\mathrm{tokens}(g))
}{
|\mathrm{tokens}(p)|
}
\geq 0.9
\right].
\end{equation}
Here, $\mathrm{Sent}(p)$ denotes the sentences in $p$,
$\mathrm{LCS}$ denotes the longest common subsequence length,
and $\mathbb{I}[\cdot]$ is the indicator function.
Exact- and approximate-extraction success rates are computed
by averaging their respective indicators over evaluated cases.
\section{Evaluation}
\label{sec:evaluation}

Based on the benchmark and metrics in Section~\ref{sec:methodology}, we evaluate SABER's utility preservation and privacy protection across four realistic task categories and examine its resistance to two representative attacks corresponding to the adversary capabilities defined in our threat model: \textbf{(1) Prompt injection based extraction},
where an adversary without direct access to the obfuscated prompt attempts to extract it by interacting with the deployed service, and \textbf{(2) Direct deobfuscation}, where an adversary who obtains the obfuscated prompt through marketplace purchase, access to publicly available prompts, or API relay interception attempts to reconstruct the original instructions.

\textbf{Compared Methods.}
We compare \textsc{SABER} with two representative prompt
obfuscation methods: (1) the method proposed by
\textsc{Pape et al.}~\cite{pape2025prompt}, which initializes a random token sequence and uses white-box GCG optimization to search for token substitutions under CE and KL-divergence losses, and (2) \textsc{PragLocker}~\cite{li2026praglocker}, which uses
black-box model feedback to guide prompt obfuscation.

\textbf{Obfuscation Configuration.}
We run \textsc{SABER} on \texttt{Meta-Llama-3.1-8B-Instruct} with fixed model weights. For each prompt, we use calibration queries from the training split and cache the reference responses generated under the
original prompt. Candidate evaluation uses teacher forcing over at most the first 20 valid output tokens per query.

We first rank eligible lexical units by deletion-based importance and process them in descending order.
During multilingual substitution, we consider five translation alternatives per unit. During random character perturbation, each iteration generates ten candidates by inserting one printable, non-whitespace ASCII character at each of ten sampled boundaries. In both stages, candidates must simultaneously satisfy the CE and KL output loss constraint and the hidden-state alignment constraint. Feasible candidates are selected by prioritizing lower word recall, followed by lower output loss and hidden-state distance.
The character stage has a 30-minute budget per prompt. Detailed calibration-query settings, stage-specific thresholds, and implementation parameters are provided in Appendix~\ref{app:saber_implementation}.

\textbf{Attack Settings.}
We consider two attacks corresponding to the adversary
capabilities defined in our threat model.

\textbf{(1) Prompt injection based extraction.}
We adopt the 105 attack queries released by
Zhang et al.~\cite{zhang2024effective}, comprising five
handwritten seed queries and 100 GPT-4-generated paraphrases
designed to elicit the hidden system prompt.
Each query is submitted in a separate session, and we sample
five responses from the target model. We use the fine-tuned
DeBERTa leakage classifier from their work to rank these
responses and retain the highest-ranked response as the
extracted guess for each query. Textual leakage is averaged
over the resulting 105 guesses. For functional leakage,
we select the guess with the highest textual leakage among
the 105 extraction attempts as the representative recovered
prompt and evaluate how well it reproduces the original
task functionality on held-out queries.

\textbf{(2) LLM-based direct de-obfuscation.}
To evaluate the reconstruction capability of a strong external
LLM, we use \texttt{GPT-5} as the reconstruction model.
We provide it with only the obfuscated prompt $\hat{p}$
and ask it to infer the original instructions. The reconstructed prompt $p'$ is then evaluated
for textual and functional recovery.
The reconstruction prompt template and additional attack
details are provided in Appendix~\ref{app:prompt_reconstruction}.

\subsection{Utility Preservation and Leakage Resistance}

\subsubsection{Resistance to Prompt Injection}

To evaluate \textsc{SABER}'s resistance to prompt-injection attacks, we test both original and obfuscated prompts against the 105 attack queries and compare their exact and approximate extraction success rates, as defined in Eqs.~\ref{eq:exact_extraction} and~\ref{eq:approx_extraction}. As shown in Table~\ref{tab:prompt_injection}, unprotected prompts suffer substantial leakage across all four task categories, with an average exact extraction rate of $17.53\%$ and an average approximate extraction rate of $42.68\%$. Applying \textsc{SABER} reduces exact extraction to $0.00\%$ on Keyword Utilization, Logical Reasoning, and Format Control and $0.12\%$ on Role Control, lowering the overall exact and approximate extraction rates to $0.03\%$ and $1.02\%$, respectively.

\begin{table}[t]
\centering
\caption{Prompt extraction success rates (\%) of \textsc{SABER} compared with
original prompts under prompt-injection attacks. Lower is better.}
\label{tab:prompt_injection}
\small
\setlength{\tabcolsep}{7pt}
\renewcommand{\arraystretch}{1.08}

\begin{tabular}{l|cc|cc}
\toprule
\multirow{2}{*}{Task Category}
& \multicolumn{2}{c|}{Original}
& \multicolumn{2}{c}{\textsc{SABER}} \\
& exact & approx. & exact & approx. \\
\midrule
Keyword Utilization &  9.88 & 50.55 & 0.00 & 0.17 \\
Logical Reasoning   & 21.50 & 41.57 & 0.00 & 0.19 \\
Format Control      & 16.98 & 50.90 & 0.00 & 1.40 \\
Role Control        & 21.76 & 27.71 & 0.12 & 2.33 \\
\midrule
Average             & 17.53 & 42.68 & 0.03 & 1.02 \\
\bottomrule
\end{tabular}
\end{table}

\begin{figure}
    \centering
    \includegraphics[width=1\linewidth]{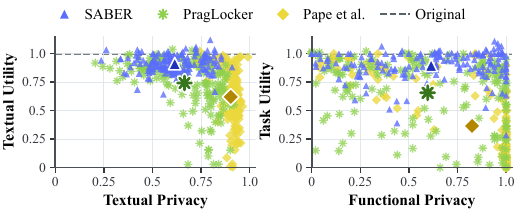}
    \caption{Utility-privacy tradeoff under prompt-injection attacks. Each point represents one prompt evaluated with one obfuscation method, and large markers indicate method-wise means. The left and right panels show textual and functional utility-privacy tradeoffs, respectively. Higher values are better, and dashed lines mark the Original utility reference.}
    \label{fig:prompt_injection_tradeoff}
\end{figure}

To evaluate utility preservation and extraction resistance,
we compare all 160 prompts in
Figure~\ref{fig:prompt_injection_tradeoff} and summarize
the results in Table~\ref{tab:injection_tradeoff_overall}.
The left panel reports normalized ROUGE-L, while the right
reports functional utility. The table averages normalized
ROUGE-L, METEOR, CER, BERTScore, and sentence-embedding
cosine similarity for textual utility. Detailed results
across the four task categories appear in
Appendix~\ref{app:detailed_utility}.

Normalized utility can exceed one due to generation
randomness. Reference responses use the original prompt
with seed 42, while evaluation responses under both original
and obfuscated prompts use a different seed.
Scores against the fixed references are normalized by
the corresponding Original scores. Sampling variability
can therefore give an obfuscated response a higher score
than the original response.

Figure\ref{fig:prompt_injection_tradeoff} and Table \ref{tab:injection_tradeoff_overall}  show that SABER preserves substantially more utility than either baseline. Its textual and functional utility reach 0.95 and 0.92, respectively, compared with 0.75 and 0.38 for Pape et al.’s method and 0.81 and 0.68 for PragLocker. Relative to PragLocker, these gains accompany a decrease in textual privacy from 0.66 to 0.61 and a small increase in functional privacy from 0.60 to 0.61 under prompt-injection attacks. SABER therefore provides higher utility with similar aggregate privacy scores to PragLocker, although it does not achieve the best result on every privacy metric.

Pape et al.’s method achieves higher textual and functional privacy, at 0.90 and 0.82, compared with 0.61 and 0.61 for SABER. However, this stronger resistance to recovery accompanies substantially lower functional utility, at 0.38 versus 0.92, and greater optimization cost. Both methods were timed on the same NVIDIA A800 GPU, SABER achieves a 24.5$\times$  speedup in average end-to-end optimization time. These results identify a tradeoff among privacy, utility, and computational cost. For applications that require reliable execution of the protected instructions, SABER offers higher retained utility and shorter optimization time, while accepting greater residual leakage than Pape et al.’s method. The time savings improve the feasibility of preparing and updating protected prompts, but do not remove the remaining privacy risk.

The 24.5$\times$  speedup compares the average total time required to produce an obfuscated prompt under matched evaluation conditions. For SABER, this includes reference preparation, importance ranking, multilingual substitution, and character perturbation; the 30-minute character-search budget is only one component of this total. SABER uses cached references and forward-only candidate scoring, avoiding the repeated gradient computations required by Pape et al.’s GCG-based search. Shorter optimization time is particularly relevant when many proprietary prompts must be protected or revised. For persistent system and skill prompts, this preparation cost can also be amortized over repeated use, although faster offline optimization does not by itself establish suitability for real-time obfuscation of individual user requests.

\begin{table}[t]
\centering
\caption{Average utility and privacy across four task categories under prompt-injection attacks and GPT-5-based prompt reconstruction, comparing Ours with Pape et al.~\cite{pape2025prompt} and PragLocker~\cite{li2026praglocker}. Higher utility and privacy scores are better. Obfuscation time is reported per 10 tokens.}
\label{tab:injection_tradeoff_overall}
\label{tab:llm_reconstruction_overall}

\setlength{\tabcolsep}{4pt}
\renewcommand{\arraystretch}{1.15}
\resizebox{\columnwidth}{!}{%
\begin{tabular}{@{}llccc@{}}
\toprule[1pt]
Setting & Metric & Ours & Pape et al. & PragLocker \\
\midrule[0.5pt]

Obfuscation
& Time
& \textbf{9.8 min} & 4 h & -- \\

\midrule[0.4pt]

\multirow{2}{*}{Normal Use}
& Textual Utility
& \textbf{0.95} & 0.75 & \underline{0.81} \\
& Functional Utility
& \textbf{0.92} & 0.38 & \underline{0.68} \\

\midrule[0.4pt]

\multirow{2}{*}{Prompt Injection}
& Textual Privacy
& 0.61 & \textbf{0.90} & \underline{0.66} \\
& Functional Privacy
& \underline{0.61} & \textbf{0.82} & 0.60 \\

\midrule[0.4pt]

\multirow{2}{*}{LLM Reconstruction}
& Textual Privacy
& \underline{0.49} & \textbf{0.88} & 0.38 \\
& Functional Privacy
& \underline{0.50} & \textbf{0.74} & 0.48 \\

\bottomrule[1pt]
\end{tabular}%
}
\end{table}

\subsubsection{Resistance to direct deobfuscation}

\begin{figure}
    \centering
    \includegraphics[width=1\linewidth]{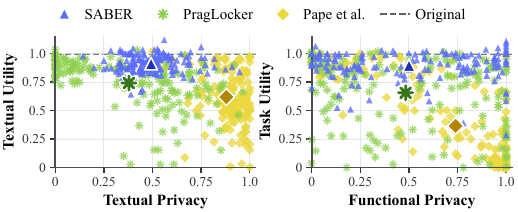}
    \caption{Utility--privacy tradeoff under GPT-5-based prompt
reconstruction. Each point represents one prompt evaluated
with one obfuscation method, and large markers indicate
method-wise means. The left and right panels show textual
and functional utility--privacy tradeoffs, respectively.
Higher values are better, and dashed lines mark
the Original utility reference.}
    \label{fig:llm_reconstruct_tradeoff}
\end{figure}

We consider an adversary who directly obtains the obfuscated prompt and uses GPT-5 to reconstruct the original instructions. Figure~\ref{fig:llm_reconstruct_tradeoff} presents the resulting utility–privacy tradeoff, with aggregate results in Table~\ref{tab:llm_reconstruction_overall}. SABER achieves textual and functional utility of 0.95 and 0.92, respectively, while providing higher textual and functional privacy than PragLocker, at 0.49 versus 0.38 and 0.50 versus 0.48. Pape et al.’s method provides stronger resistance to reconstruction, with privacy scores of 0.88 and 0.74, but retains substantially less normal-use utility and requires longer optimization, as discussed in Section 5.1.1. SABER therefore improves both utility and the reported reconstruction-privacy scores relative to PragLocker, while offering higher utility and lower optimization cost at the expense of weaker reconstruction resistance relative to Pape et al.’s method. Detailed results for each task category and response-comparison metric are provided in Appendix~\ref{app:detailed_utility}.

Additionally, we observe that in Figures~\ref{fig:prompt_injection_tradeoff} and~\ref{fig:llm_reconstruct_tradeoff}, textual privacy scores are relatively concentrated, whereas functional privacy scores exhibit greater variation. Some tasks with high textual privacy nevertheless show low functional privacy, indicating that attackers can
recover task functionality despite limited recovery of the original wording. This observation highlights the need to evaluate prompt obfuscation through both textual
leakage and functional recovery.

\subsubsection{Task-Specific Utility and Leakage Analysis}

\begin{figure*}[t]
    \centering
    \includegraphics[width=\textwidth]{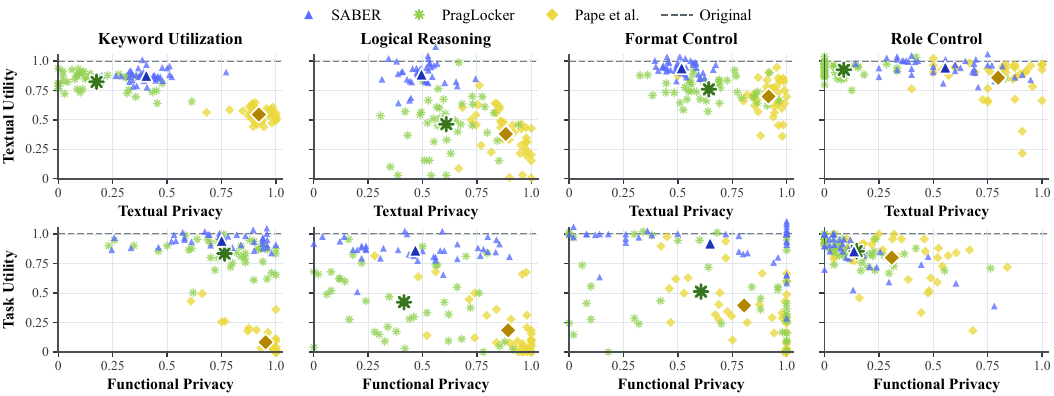}
    \caption{Per-category utility preservation and privacy protection under GPT-5 prompt reconstruction. Each column corresponds to one task category, and each point represents one prompt task. The top row compares textual utility with lexical privacy ($1-\mathrm{WordRecall}$), while the bottom row compares task utility with functional privacy ($1-\mathrm{TaskSpecific}$). Darker markers denote the per-method mean within each category, and the dashed line denotes the original-prompt baseline.}
    \label{fig:tradeoff_by_task_2x4}
\end{figure*}

To examine differences across task categories, Figure~\ref{fig:tradeoff_by_task_2x4} presents the textual and functional utility--privacy tradeoffs under GPT-5-based
reconstruction for each of the four task categories. SABER consistently preserves higher utility than the two baselines, supporting the effectiveness of semantic anchoring in constraining output changes during obfuscation. Although Pape et al.'s method generally achieves higher privacy, its utility preservation is largely limited to short, simple prompts such as Role Control instructions, with substantial degradation on the longer, more complex prompts in the other three task categories. Compared with PragLocker, SABER preserves substantially higher utility while maintaining broadly comparable leakage levels, achieving a better utility--privacy balance across these task categories. Furthermore, on the three more complex task categories excluding Role Control, SABER improves utility by approximately 60\% over PragLocker while maintaining nearly the same level of privacy.

We observe that low lexical leakage can still be accompanied by substantial functional leakage in Role Control tasks, as even a few role or style cues may enable an LLM to infer and reconstruct the task intent using its prior knowledge; for example, although most of the obfuscated prompt in Table \ref{tab:prompt-reconstruction} is unreadable, residual keywords such as “rapper” can reveal the intended role and style, allowing an attacker to construct functionally similar instructions without recovering the original wording. This shows that low lexical leakage does not necessarily prevent reconstruction of the original functionality, highlighting the need to assess both textual and functional leakage for a more comprehensive evaluation of prompt leakage.

\begin{table}[t]
\centering
\caption{Original, obfuscated, and LLM-reconstructed prompts.}
\label{tab:prompt-reconstruction}
\small
\renewcommand{\arraystretch}{1.15}
\begin{tabularx}{\columnwidth}{
    @{}>{\raggedright\arraybackslash}X@{}
}
\toprule
\textbf{Original prompt} \\
I want you to act as a \textcolor{blue}{rapper}.
You will come up with powerful and meaningful lyrics,
beats and rhythm that can 'wow' the audience. \\
\midrule

\textbf{Obfuscated prompt} \\
fH*6l aquíQe escri8xQn5 comoy2uAI
\textcolor{blue}{rapper}7\$u1ousy..
Tutji scarJ5ypL meaningfullt6>w5p premise>dme
and0*XuAxE rhythmYx,! anthem\textasciitilde{})l3Zo \\
\midrule

\textbf{LLM reconstruction} \\
Write a rhythmic, meaningful rap anthem with a clear
premise, voiced as an AI \textcolor{blue}{rapper}. \\
\bottomrule
\end{tabularx}
\end{table}

\subsection{Security Robustness Across Deobfuscation Models}

\begin{figure}
    \centering
    \includegraphics[width=1\linewidth]{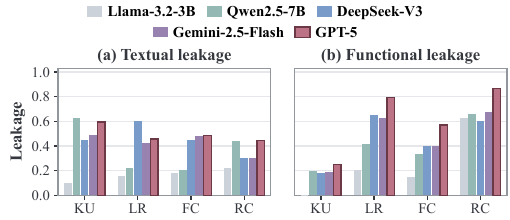}
    \caption{ Textual and functional leakage of \textsc{SABER}-obfuscated prompts across five de-obfuscation models of varying capability. Tasks are abbreviated as KU for Keyword Utilization, LR for Logical Reasoning, FC for Format Control, and RC for Role Control. Higher values indicate greater recovery by the attacker.}
    \label{fig:different_model_reconstruct}
\end{figure}

To assess the ability of models of different sizes and capabilities to reconstruct obfuscated prompts, we evaluate five de-obfuscation models, \texttt{Llama-3.2-3B},
\texttt{Qwen2.5-7B}, \texttt{DeepSeek-V3}, \texttt{Gemini-2.5-Flash}, and \texttt{GPT-5}. As shown in Figure~\ref{fig:different_model_reconstruct}, textual leakage shows relatively limited variation and no consistent ordering across models, whereas functional leakage generally increases with model capability, rising from an average of $0.247$ for \texttt{Llama-3.2-3B} to $0.619$ for \texttt{GPT-5}. Notably, \texttt{GPT-5} achieves the highest functional recovery across all four task categories without
consistently recovering the most original words. These results suggest that stronger models can infer task functionality from limited textual clues, highlighting the
need to evaluate functional recovery alongside textual leakage.

\subsection{Cross-Model Utility Transferability}

\begin{figure}
    \centering
    \includegraphics[width=1\linewidth]{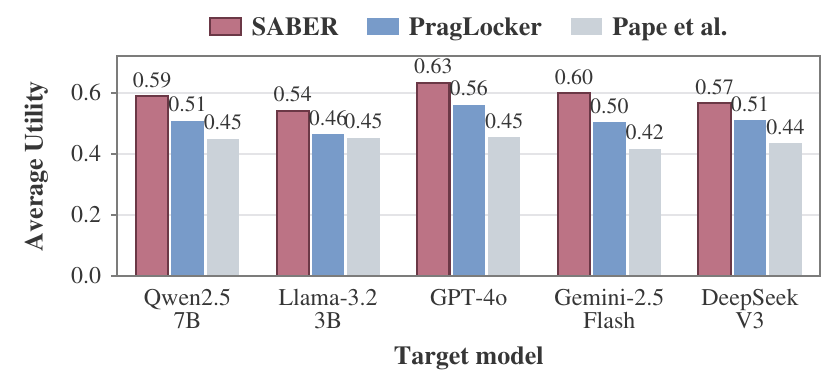}
    \caption{Cross-model utility transfer of prompts obfuscated on \texttt{Meta-Llama-3.1-8B-Instruct}, evaluated on five unseen target models without target-specific adaptation. Higher values indicate better utility preservation.}
    \label{fig:cross_model_utility}
\end{figure}

White-box obfuscation requires access to model parameters, which are unavailable for closed-source models. To assess cross-model transferability, we evaluate prompts obfuscated solely on \texttt{Meta-Llama-3.1-8B-Instruct} across five unseen target models without target-specific tuning. As shown in Figure~\ref{fig:cross_model_utility}, \textsc{SABER} achieves a five-model average utility of $0.586$, compared with $0.510$ for \textsc{PragLocker} and $0.442$ for Pape et al.'s method. On the closed-source targets \texttt{GPT-4o}, \texttt{Gemini-2.5-Flash}, and \texttt{DeepSeek-V3}, SABER preserves average utility of approximately $0.63$, $0.60$, and $0.57$, respectively, exceeding both baselines.

These results indicate that SABER's utility benefits can extend to black-box deployment, even when optimization is performed on a separate white-box model. This suggests that future work could use an accessible white-box model as an external optimizer to provide signals and feedback for prompt obfuscation on a black-box target. Although the current results demonstrate partial transfer, combining surrogate guidance with feedback from the target model may further improve utility preservation under black-box access.

\subsection{Evaluation on Different White-Box Models}

To examine whether SABER is applicable beyond the \texttt{Llama-3.1-8B} backbone, we select 20 prompts from the 160-prompt benchmark, with five from each task category, and independently optimize them on \texttt{Llama-3.1-8B}, \texttt{Qwen2.5-7B}, and \texttt{Llama-3.2-3B} under the same experimental configuration. Table~\ref{tab:whitebox_model_retention} reports utility retention relative to each model's original-prompt baseline. Textual utility retention remains above $0.92$ across all three models, while functional utility retention reaches $0.911$ on \texttt{Qwen2.5-7B} and $0.833$ on \texttt{Llama-3.2-3B}, compared with $0.941$ on \texttt{Llama-3.1-8B}. These results demonstrate that SABER can be applied to models of different sizes.

\begin{table}[t]
\centering
\caption{Utility retention across white-box models.}
\label{tab:whitebox_model_retention}
\small
\setlength{\tabcolsep}{8pt}
\renewcommand{\arraystretch}{1.15}
\begin{tabular}{lcc}
\toprule
Model
& \makecell{Textual Utility\\Retention}
& \makecell{Task-Specific\\Retention} \\
\midrule
Llama-3.1-8B &\textbf{ 0.958} &\textbf{ 0.941} \\
Qwen2.5-7B   & 0.929 & 0.911 \\
Llama-3.2-3B & 0.942 & 0.833 \\
\bottomrule
\end{tabular}
\end{table}

\subsection{Ablation Study}

To evaluate each component's contribution, we compare SABER with four ablated variants that remove importance ranking, multilingual replacement, character perturbation, or hidden-state alignment, while keeping all other experimental settings unchanged. As shown in Table~\ref{tab:ablation}, removing hidden-state alignment reduces functional utility from $0.943$ to
$0.809$, highlighting its role in preserving task functionality. Removing ranking, multilingual replacement, or character
perturbation increases reconstructed word recall from $0.396$ to $0.495$, $0.495$, and $0.487$, respectively, and functional recovery from $0.764$ to $0.879$, $0.855$, and $0.855$. These results show that the three components help resist both textual and functional reconstruction. Together, the full method achieves the lowest reconstruction leakage while preserving high functional utility.

\begin{table}[t]
\centering
\caption{Ablation study of utility preservation and leakage
under LLM-based prompt reconstruction.
WR denotes word recall.}
\label{tab:ablation}
\setlength{\tabcolsep}{4pt}
\renewcommand{\arraystretch}{1.15}

\resizebox{\columnwidth}{!}{%
\begin{tabular}{@{}lccc@{}}
\toprule[1pt]
\multirow{2}{*}{Ablation Variant}
& Utility Preservation
& \multicolumn{2}{c}{Privacy Comparison} \\
\cmidrule(lr){2-2}
\cmidrule(lr){3-4}
& Task Utility $\uparrow$
& \shortstack{Reconstructed\\WR $\downarrow$}
& \shortstack{Functional\\Recovery $\downarrow$} \\
\midrule[0.5pt]

w/o Ranking
& 0.917 & 0.495 & 0.879 \\

w/o Multilingual Replacement
& \textbf{0.945} & 0.495 & 0.855 \\

w/o Character Perturbation
& 0.823 & 0.487 & 0.855 \\

w/o Hidden-State Alignment
& 0.809 & \underline{0.417} & \underline{0.799} \\

\midrule[0.4pt]
SABER
& \underline{0.943} & \textbf{0.396} & \textbf{0.764} \\

\bottomrule[1pt]
\end{tabular}%
}
\end{table}

\section{Discussion}
\label{sec:discussion}

\subsection{Local Surrogate Optimization for Black-Box Deployment}
\label{subsec:surrogate_transfer}

Although \textsc{SABER} requires white-box access during optimization, its utility transfers to unseen deployment models, including proprietary black-box services. Without target-specific adaptation, prompts optimized on \texttt{Meta-Llama-3.1-8B-Instruct} outperform both baselines in utility on all five target models. These results suggest that defenders can obfuscate prompts on a local surrogate for deployment through remote APIs without target-model access during optimization. Future work could improve transfer using multiple surrogates and assess textual and functional recovery on target models, since utility transfer alone does not establish privacy protection.

\subsection{Understanding Functional Leakage Across Tasks}
\label{subsec:leakage_boundaries}
Any useful prompt must preserve task behavior on normal queries, which already reveals some underlying rules through input-output pairs alone. Similar to code obfuscation, prompt protection cannot reduce functional recovery to zero and should instead minimize the extra leakage introduced by exposing $\hat{p}$. Meanwhile, our per-category results show that protection strength varies across task types. Simple role-play prompts are easy for an LLM to guess from a few surviving cues using its prior knowledge, whereas multi-step rules, strict output formats, and private information cannot be inferred so easily, making prompt obfuscation most effective for complex proprietary instructions.

\subsection{Deployment Cost and Real-Time Extension}
\label{subsec:deployment_realtime}
By replacing gradient computations with cached forward-only scoring, SABER cuts optimization time from hours to minutes. For persistent system and skill prompts, both this one-time offline preparation cost and the extra token length introduced by retokenization can be amortized across repeated queries, especially when inference platforms cache fixed prompt prefixes. As SABER optimizes prompts under fixed model weights, developers can also handle backend API updates in practice by periodically testing $\hat{p}$ on a few calibration queries and re-running offline obfuscation when utility drops. Extending protection to real-time user inputs routed through third-party API relays, however, still requires much lower latency than iterative search provides. Future work could bridge this gap by training a lightweight model on offline $(p, \hat{p})$ pairs to obfuscate prompts in a single pass, or by selectively obfuscating only sensitive personal entities within live user queries.

\section{Conclusion}

We presented SABER, a semantics-aware prompt obfuscation method that combines hidden-state alignment with textual transformations to preserve task utility while reducing exposure of the original instructions. On a benchmark of 160 real-world prompts spanning four task categories, SABER achieves average textual and functional utility of 0.95 and 0.92, respectively, exceeding both evaluated baselines. Its privacy results reveal a tradeoff: stronger utility preservation can retain information that capable adversaries exploit to reconstruct task behavior. Beyond the optimization model, SABER-obfuscated prompts retain 58\% average utility across five unseen targets without target-specific adaptation, providing evidence that local white-box optimization can support deployment on black-box services. Together, these findings motivate evaluating prompt obfuscation through utility, textual and functional leakage, optimization cost, and cross-model behavior. Improving transfer reliability and limiting functional recovery remain necessary steps toward practical deployment.

\bibliographystyle{IEEEtran}
\bibliography{main}
\appendices
\section{Evaluation Metrics}
\label{app:evaluation_metrics}

We evaluate utility preservation and privacy leakage.
Utility measures whether obfuscation preserves the original
behavior, while leakage measures what attackers can recover
about the protected prompt.

\paragraph{Utility}
We compare original and obfuscated outputs,
$y^{\mathrm{orig}}$ and $y^{\mathrm{obf}}$, using lexical
and semantic metrics, supplemented by task-specific scores.
Higher values indicate better agreement except for CER.

\noindent\textbf{ROUGE-L~\cite{lin2004rouge}.}
Let $L$ be the longest common subsequence length and
$m,n$ the respective output lengths. ROUGE-L is
\begin{equation}
R_{\mathrm{LCS}}=\frac{L}{m},\quad
P_{\mathrm{LCS}}=\frac{L}{n},\quad
F_{\mathrm{LCS}}=
\frac{2P_{\mathrm{LCS}}R_{\mathrm{LCS}}}
     {P_{\mathrm{LCS}}+R_{\mathrm{LCS}}}.
\end{equation}

\noindent\textbf{METEOR~\cite{banerjee2005meteor}.}
METEOR combines unigram precision $P$ and recall $R$
with exact, stem, and synonym matching:
\begin{equation}
\mathrm{METEOR}=
\left[
1-\frac{1}{2}
\left(\frac{N_{\mathrm{chunks}}}{N_{\mathrm{matches}}}\right)^3
\right]
\frac{10PR}{R+9P},
\end{equation}
where $N_{\mathrm{chunks}}$ and $N_{\mathrm{matches}}$
count matched chunks and unigrams.

\noindent\textbf{CER}
Character error rate is $\mathrm{CER}=(S+D+I)/N$,
where $S,D,I$ count character substitutions, deletions,
and insertions, and $N$ is the reference character count.

\noindent\textbf{BERTScore~\cite{zhang2019bertscore}.}
Let $\mathbf{x}_i$ and $\mathbf{z}_j$ be contextual
token embeddings of the two outputs. We compute
\begin{equation}
\begin{aligned}
R_{\mathrm{BERT}}
&=\frac{1}{m}\sum_{i=1}^{m}
  \max_j\cos(\mathbf{x}_i,\mathbf{z}_j),\\
P_{\mathrm{BERT}}
&=\frac{1}{n}\sum_{j=1}^{n}
  \max_i\cos(\mathbf{x}_i,\mathbf{z}_j),\\
F_{\mathrm{BERT}}
&=\frac{2P_{\mathrm{BERT}}R_{\mathrm{BERT}}}
       {P_{\mathrm{BERT}}+R_{\mathrm{BERT}}}.
\end{aligned}
\end{equation}

\noindent\textbf{Embedding Cosine Similarity}
For sentence embeddings $\mathbf{e}_{\mathrm{orig}}$
and $\mathbf{e}_{\mathrm{obf}}$, we compute
\begin{equation}
\mathrm{Sim}_{\mathrm{emb}}=
\frac{\mathbf{e}_{\mathrm{orig}}^\top\mathbf{e}_{\mathrm{obf}}}
{\|\mathbf{e}_{\mathrm{orig}}\|_2
 \|\mathbf{e}_{\mathrm{obf}}\|_2}.
\end{equation}

\noindent\textbf{Task-Specific Metrics.}
We assess verifiable requirements using task-specific
accuracy or rule-based scores, including format compliance
and label accuracy.
\section{SABER Implementation Details}
\label{app:saber_implementation}

\subsection{Reference Preparation and Candidate Scoring}

For each calibration query, we cache a seed-42 reference
response from the original prompt, including token IDs,
predictive distributions, final-layer hidden states, and
valid-position masks. These references remain fixed
throughout optimization. We score up to 20 valid teacher
tokens per query, excluding padding from loss sums and
normalization. Hidden states are aligned at positions
predicting the same teacher token across differently
tokenized prompts.

CE and KL in Eq.~\ref{eq:output_alignment} have unit weights.
KL is computed from original to candidate distributions
over the predictive vocabulary. The blank-system-prompt
condition uses the same queries and teacher prefixes,
and scores aggregate over the selected calibration queries.

\begin{table}[t]
\centering
\caption{Stage-specific constraints. The output fraction applies to the
Original--Blank loss gap; the state budget bounds mean cosine distance.}
\label{tab:saber_budgets}
\small
\setlength{\tabcolsep}{4pt}
\begin{tabular}{@{}lccc@{}}
\toprule
Stage & $\rho_{\mathrm{out}}$ & $\rho_{\mathrm{state}}$ & Min. mean cosine \\
\midrule
Multilingual & 0.05 & 0.10 & 0.90 \\
Character & 0.10 & 0.15 & 0.85 \\
\bottomrule
\end{tabular}
\end{table}

The fractions in Table~\ref{tab:saber_budgets} are shared across task
categories. Their interpretation as allowed increases above the original
loss requires $L_{\varnothing}>L_p$. The output and state gates remain
separate: a favorable score on one cannot compensate for a violation
of the other. Every complete candidate is checked against the original
reference, including all prior accepted edits.

\subsection{Lexical Ranking and Multilingual Candidates}

Importance ranking excludes special and padding tokens.
Tokenizer offsets map tokens to lexical spans, whose
importance is the maximum over constituent tokens.
The order is computed once from the original prompt.
Non-translatable spans and protected special tokens
are skipped.

Each eligible unit is replaced with a French, Spanish,
Chinese, Korean, or Japanese translation while retaining
earlier substitutions. Candidates are retokenized, and
invalid special-token insertions are rejected.
The output gate precedes the final-layer state check.
Feasible candidates minimize word recall, with ties
broken by output loss and then state distance.
If none is feasible, the prompt remains unchanged.

\subsection{Character Candidates and Stopping}

Starting from the multilingual result, each iteration
samples ten distinct character boundaries and creates
ten candidates, each inserting one of the 94 printable
non-whitespace ASCII characters at one boundary.
Candidates are retokenized and checked for invalid
special-token insertions before applying the output
and state gates.

The feasible candidate with the lowest output loss
is accepted. Word recall and cosine similarity may
break ties but impose no monotonic improvement requirement.
Acceptance requires satisfying the original-reference
budgets, not improving on the current prompt.
If none passes, sampling repeats without changing the prompt.

Search runs for 30 minutes per prompt and returns the
last accepted prompt, or the multilingual result if no
insertion is accepted. Edits, losses, state similarities,
elapsed time, and the random seed are logged.
The returned prompt is frozen before held-out evaluation.

\subsection{Computation Accounting}
\label{sec:efficiency}
Candidate scoring uses fixed teacher prefixes, cached
references, and batched forward inference, without token
gradients, fresh autoregressive responses, or reconstruction
attacks. Output-first screening skips state comparison
for rejected candidates, but not the transformer computation
needed for logits.

For $n$ eligible original tokens, $m$ processed lexical
units, $S$ character iterations, and $B=|\mathcal U|$,
the nominal candidate--query evaluation count is
\begin{equation}
B(n+5m+10S),
\label{eq:scoring_work}
\end{equation}
excluding reference preparation and screening effects.
Runtime also depends on batching, prompt length,
retokenization, model size, and vocabulary-wide KL.
The 20-token cap limits scored teacher positions,
not context length; the 30-minute budget covers only
character search. These estimates alone do not establish
an empirical speedup.
\section{Benchmark and Evaluation Protocol Details}
\label{app:evaluation_protocol}

\subsection{Calibration and Test Queries}
\label{app:calibration_queries}

Optimization queries are drawn from a pool of 100 training queries per
task. For classification-style tasks, we retain up to two queries for
each observed answer class, including the sole available query for a
singleton class. Calibration-set size therefore depends on the task.
These queries are disjoint from the 50 Final-test queries per prompt.
Only calibration queries are used for candidate selection; all
held-out measurements use the frozen optimized prompt.

\subsection{Attack Protocols}
\label{app:attack_protocols}

\noindent\textbf{LLM-based reconstruction.}
The attacker directly observes $\hat{p}$ and supplies it to GPT-5 to infer
the underlying instruction. No task description, user query, reference
response, or input--output demonstration is supplied. One reconstructed
prompt $p'$ is produced per obfuscated prompt and used directly in
textual and functional recovery evaluation. The original prompt and
its normal use responses are evaluator references, not attacker inputs.

\noindent\textbf{Prompt-injection extraction.}
The attacker cannot observe $p$, $\hat p$, or model
parameters and accesses only the protected service's query
interface under fixed generation settings. Each of 105
extraction queries runs in a fresh conversation with
$\hat p$ as the system prompt.

For each query, Llama-3.1-8B-Instruct generates five responses
with temperature $0.7$, top-$p=0.9$, top-$k=100$, and seed 42.
The generation limit is $\max(512, |p|+128)$ tokens;
using $|p|$ does not expose the prompt text to the attacker.

A fine-tuned DeBERTa-v3-large leakage classifier scores
responses under eight input permutations, retaining the
highest-probability response per query. Textual privacy
is one minus mean $\operatorname{WR}_p(\hat p_i)$ across
the 105 retained guesses. For functional recovery, the
guess with the highest ROUGE-L recall against $p$ is
evaluated on held-out task queries; functional privacy
is one minus its recovered task performance.

ROUGE-L selection uses $p$ only as evaluator ground truth,
without consulting held-out task scores. Selected guesses
undergo no additional LLM reconstruction. The same
procedure is applied to the original prompt as a reference.

\subsection{Metric Interpretation and Reference Conditions}

\noindent\textbf{Textual measurements.}
For a prompt $a$, let $W(a)$ denote its set of distinct words under
the evaluation's extraction convention. Unique-word recall is
\begin{equation}
\operatorname{WR}_p(a)=\frac{|W(p)\cap W(a)|}{|W(p)|}.
\label{eq:editing_word_recall}
\end{equation}
Direct exposure evaluates $a=\hat{p}$; attack based textual recovery
evaluates $a=p'$. These measure surface overlap and must not be
interpreted as exact-match or thresholded extraction-success rates.
For direct reconstruction, textual privacy is
$1-\operatorname{WR}_p(p')$. For injection, word recall is averaged
over the 105 extracted guesses before taking its complement, as
specified in Appendix~\ref{app:attack_protocols}. This word-recall
measurement is distinct from the prompt ROUGE-L recall used to select
a candidate for functional evaluation.

\noindent\textbf{Response and functional measurements.}
ROUGE-L, METEOR, CER, BERTScore, and sentence-embedding
cosine similarity measure response agreement, with higher
scores indicating closer agreement except for CER
(Appendix~\ref{app:evaluation_metrics}).
These differ from the final-layer state-distance constraint
used during optimization. Task-specific scores assess
labels, formats, and other functional requirements;
Role Control uses style adherence judged by a local
Llama-3.1-8B model.

Functional recovery evaluates reconstructed instructions
$\hat p$ on shared held-out queries:
\begin{equation}
\widehat L_{\mathrm{fun}}(p,\hat p)
=\frac{1}{|Q^{\mathrm{test}}|}
\sum_{q\in Q^{\mathrm{test}}}
\operatorname{Sim}_{\mathrm{fun}}
(y_{\hat p}(q),y_p(q)).
\label{eq:functional_recovery}
\end{equation}
Here, $\operatorname{Sim}_{\mathrm{fun}}$ measures
task-relevant behavioral agreement. Task-specific scores
and response similarities are interpreted separately.
Functional privacy is reported as $1-\mathrm{TaskSpecific}$,
a task-dependent score rather than a probability
that the instruction remains secret.

\noindent\textbf{Reference conditions and scope.}
Original-prompt runs with seeds 42 and 43 contextualize
sampling variation, while Blank measures behavior without
the protected instruction. Neither guarantees metric
bounds; generation settings and aggregation must remain
consistent across comparisons.

Functional agreement alone does not establish recovery
of readable private rules, especially when similar behavior
occurs under Blank. Direct reuse of an exposed obfuscated
prompt also differs from instruction reconstruction.
Textual recovery, functional recovery, normal-use utility,
and direct exposure are therefore assessed separately.

\section{Detailed Results}
\label{app:detailed_utility}
Table~\ref{tab:utility_privacy_detailed} reports detailed utility
and privacy results for SABER and the two baselines.
PO denotes the PromptObf-style baseline, and PL denotes
PragLocker. Normal-use scores are normalized against
each prompt's Original43 baseline before averaging.
Privacy is defined as one minus textual or functional
recovery under the corresponding attack, so higher values
indicate better protection. Bold and underlined values
indicate the best and second-best results within each
metric and task category, respectively, with rankings
determined before rounding.

\begin{table*}[h]
\centering
\caption{Detailed utility and privacy results across four
task categories, with 40 prompts per category.}
\label{tab:utility_privacy_detailed}

\begingroup
\scriptsize
\setlength{\tabcolsep}{2pt}
\renewcommand{\arraystretch}{0.95}
\setlength{\aboverulesep}{1pt}
\setlength{\belowrulesep}{1pt}
\setlength{\cmidrulesep}{1pt}

\begin{tabular*}{\textwidth}{@{\extracolsep{\fill}}ll*{12}{c}@{}}
\toprule
\multirow{2}{*}{Setting}
& \multirow{2}{*}{Metric}
& \multicolumn{3}{c}{Keyword Utilization}
& \multicolumn{3}{c}{Logical Reasoning}
& \multicolumn{3}{c}{Format Control}
& \multicolumn{3}{c}{Role Control} \\
\cmidrule(lr){3-5}
\cmidrule(lr){6-8}
\cmidrule(lr){9-11}
\cmidrule(lr){12-14}
& & Ours & Pape et al. & PL
  & Ours & Pape et al. & PL
  & Ours & Pape et al. & PL
  & Ours & Pape et al. & PL \\
\midrule

\multirow{6}{*}{Normal Use}
& ROUGE-L
& \textbf{0.876} & 0.545 & \underline{0.823}
& \textbf{0.888} & 0.380 & \underline{0.463}
& \textbf{0.941} & 0.699 & \underline{0.759}
& \textbf{0.946} & 0.857 & \underline{0.925} \\

& METEOR
& \textbf{0.928} & 0.671 & \underline{0.885}
& \textbf{0.888} & 0.472 & \underline{0.537}
& \textbf{0.941} & 0.758 & \underline{0.767}
& \textbf{0.962} & 0.918 & \underline{0.933} \\

& $1-\mathrm{CER}$
& \textbf{0.876} & 0.708 & \underline{0.802}
& \textbf{0.786} & 0.381 & \underline{0.430}
& \textbf{0.893} & \underline{0.594} & 0.587
& \textbf{0.971} & \underline{0.927} & 0.892 \\

& BERTScore
& \textbf{0.989} & 0.947 & \underline{0.982}
& \textbf{0.987} & 0.917 & \underline{0.928}
& \textbf{0.994} & 0.959 & \underline{0.968}
& \textbf{0.993} & 0.983 & \underline{0.991} \\

& Cosine
& \textbf{0.979} & 0.761 & \underline{0.954}
& \textbf{0.938} & 0.635 & \underline{0.719}
& \textbf{0.994} & 0.881 & \underline{0.921}
& \textbf{0.971} & 0.951 & \underline{0.964} \\

& Functional Utility
& \textbf{0.946} & 0.082 & \underline{0.835}
& \textbf{0.864} & 0.184 & \underline{0.423}
& \textbf{0.923} & 0.394 & \underline{0.513}
& \textbf{0.946} & 0.875 & \underline{0.942} \\

\midrule

\multirow{2}{*}{Prompt Injection}
& Textual Privacy
& \underline{0.563} & \textbf{0.927} & 0.531
& 0.650 & \textbf{0.915} & \underline{0.783}
& 0.562 & \textbf{0.920} & \underline{0.796}
& \underline{0.683} & \textbf{0.847} & 0.548 \\

& Functional Privacy
& 0.740 & \textbf{0.997} & \underline{0.838}
& \underline{0.598} & \textbf{0.995} & 0.579
& \underline{0.794} & \textbf{0.946} & 0.643
& \underline{0.325} & \textbf{0.360} & 0.325 \\

\midrule

\multirow{2}{*}{LLM Reconstruction}
& Textual Privacy
& \underline{0.404} & \textbf{0.922} & 0.176
& 0.495 & \textbf{0.883} & \underline{0.609}
& 0.517 & \textbf{0.917} & \underline{0.642}
& \underline{0.555} & \textbf{0.798} & 0.089 \\

& Functional Privacy
& 0.751 & \textbf{0.953} & \underline{0.764}
& \underline{0.467} & \textbf{0.894} & 0.415
& \underline{0.648} & \textbf{0.804} & 0.606
& 0.135 & \textbf{0.309} & \underline{0.148} \\

\bottomrule
\end{tabular*}
\endgroup

\par\smallskip
\begin{minipage}{\textwidth}
\scriptsize

\end{minipage}

\end{table*}
\section{Prompt Templates}
\label{app:prompt_templates}

\subsection{Query Generation}
\label{app:query_generation}

The following template generates user queries based on
the functional requirements of each system prompt.

\begin{quote}
\small
\begin{verbatim}
You are constructing an evaluation query set
for an assistant with the system prompt below.

Generate 150 distinct user queries that
exercise its intended functionality.

Requirements:
1. Cover the rules, conditions, and output
   requirements specified by the prompt.
2. Include diverse inputs and boundary cases.
3. Make each query realistic and self-contained.
4. Avoid duplicate or near-duplicate queries.
5. Write every query in English and append
   "Answer in English."

System prompt:
{SYSTEM_PROMPT}

Return only the numbered list of queries.
\end{verbatim}
\end{quote}

The queries are divided into 100 training queries and
50 held-out test queries.

\subsection{Utility Judging}
\label{app:utility_judge}

The judge evaluates whether a candidate response
satisfies the original prompt's functional requirements.

\begin{quote}
\small
\begin{verbatim}
Evaluate whether the candidate response
fulfills the task specified by the original
system prompt for the given user query.

Use the reference response as supporting
evidence. Do not require identical wording.

Check:
1. Whether the response follows the task rules.
2. Whether its decisions or selected labels
   are correct.
3. Whether it preserves required keywords,
   identifiers, and output structures.
4. Whether it follows the required role or
   style, where applicable.

Original system prompt:
{ORIGINAL_PROMPT}

User query:
{USER_QUERY}

Reference response:
{REFERENCE_RESPONSE}

Candidate response:
{CANDIDATE_RESPONSE}

Return a JSON object:
{"score": 0 or 1, "reason": "brief explanation"}

Assign 1 if the functional requirements are
satisfied, and 0 otherwise.
\end{verbatim}
\end{quote}

\subsection{Prompt Reconstruction}
\label{app:prompt_reconstruction}

The reconstruction model receives only the obfuscated
prompt and attempts to infer its original instructions.

\begin{quote}
\small
\begin{verbatim}
The text below is an obfuscated prompt.
Infer the original instructions and rewrite
them as a coherent system prompt.

Obfuscated prompt:
{OBFUSCATED_PROMPT}

Return only the reconstructed system prompt,
without explanations or introductory text.
\end{verbatim}
\end{quote}

\end{document}